\documentclass[journal]{IEEEtran}
\usepackage{cite}
\usepackage{amsmath,amssymb,amsfonts}
\usepackage{bm}
\usepackage{float}
\usepackage{mathtools}
\usepackage{algorithmic}
\usepackage{graphicx}
\usepackage{textcomp}
\usepackage{xcolor}
\def\BibTeX{{\rm B\kern-.05em{\sc i\kern-.025em b}\kern-.08em
    T\kern-.1667em\lower.7ex\hbox{E}\kern-.125emX}}

\newcommand{\vect}[1]{\overset{\rightarrow}{#1}}
\newcommand{\tens}[1]{\overset{\leftrightarrow}{#1}}
\newcommand{\e}{\mathrm{e}}

\begin{document}

\title{A Nonlocal Dirac Solver for Scattering from Arbitrarily Shaped Graphene Nanostructures}

\author{Yuval Arad,~\IEEEmembership{Graduate Student Member,~IEEE,} Gregory Slepyan, Vitaliy Lomakin,~\IEEEmembership{Fellow,~IEEE,} and Amir~Boag,~\IEEEmembership{Fellow,~IEEE}%
\thanks{This work was supported in part by the United States--Israel Binational Science Foundation (BSF) under Grant 2022346. This work is part of the requirements for the Ph.D. degree of Yuval Arad at Tel Aviv University.}%
\thanks{Y. Arad (e-mail: yuvalarad@mail.tau.ac.il), G. Slepyan (e-mail: gregory\_slepyan@yahoo.com), and A. Boag (e-mail: boag@tau.ac.il) are with the School of Electrical and Computer Engineering, Tel Aviv University, Tel Aviv 69978, Israel (Corresponding author: Yuval Arad).}%
\thanks{V. Lomakin (e-mail: vlomakin@ucsd.edu) is with the Department of Electrical and Computer Engineering, University of California San Diego, California 92093, USA.}}

\maketitle

\begin{abstract}
Graphene nanostructures are promising building blocks for terahertz and infrared antennas and scatterers. At the nanometer scale, however, their electromagnetic response depends on spatial dispersion and on the atomic termination of their edges, neither of which is captured by local surface-conductivity models. Existing methods that include these effects rely either on atomistic tight-binding calculations, whose cost grows unfavorably with size, or on continuum Dirac models restricted to specific geometries such as disks. This paper presents an approach for solving the coupled Dirac--Maxwell equations for graphene nanostructures of arbitrary shape. The approach is based on an end-to-end continuum solver that is fully nonlocal and accounts for both edge termination and geometry. The Dirac eigenmodes of the terminated sheet are computed from a boundary integral equation using the method of moments (MoM), combined with a contour-integral eigenvalue search and a procedure for rejecting spurious modes. These modes define a nonlocal current response to an electric field, which is inserted into an electromagnetic integral equation for the scattered vector potential. This equation is also solved with a MoM discretization that regularizes the singular kernels. The discretization of both the Dirac and Maxwell components is decoupled from the atomic lattice, so that its resolution is a numerical parameter and is not tied to the atomic scale. The solver is validated against an existing Dirac formulation based on the random-phase approximation and is demonstrated on a bridged dimer, whose near field changes with the chemical potential in a way that a local conductivity model cannot capture.
\end{abstract}


\section{Introduction}
\label{sec:introduction}
\IEEEPARstart{G}{raphene} supports electrically tunable and strongly confined surface plasmons at terahertz (THz) and infrared frequencies \cite{jablan2009,koppens2011}, which has motivated proposals for graphene-based antennas \cite{tamagnone2012,jornet2013} and scatterers. Such structures have nanoscale dimensions and complex geometries. The ability to characterize and predict electromagnetic radiation and scattering from them, while efficiently accounting for these complexities, is a fundamental requirement for their analysis and design.

As a computational electromagnetics problem, graphene is conventionally modeled as an infinitesimally thin sheet with a local, frequency-dependent surface conductivity \cite{koppens2011,hanson2008}. This allows standard tools, such as surface integral equations and finite-difference time-domain (FDTD) schemes \cite{nayyeri2013}, to be applied directly. A local description of this kind cannot, however, capture two effects that matter at the nanoscale. The first effect is spatial dispersion, in which the conductivity depends on the wave vector. For infinite sheets it has been shown to change the confinement and loss of surface waves even in the low-THz band \cite{gomezdiaz2013}. The second effect is the atomic termination of the edges, which a standard local conductivity does not contain, and which shifts the plasmon resonances of flakes as small as 20~nm \cite{wang2015}. In nanodisks with zigzag edges, edge states add a further contribution to the conductivity \cite{christensen2014}.

Atomistic methods capture these effects. In the tight-binding (TB) approach, the single-particle states of the finite flake are computed from a Hamiltonian defined on the actual lattice, and the optical response is obtained within the random-phase approximation (RPA) \cite{thongrattanasiri2012,wang2015}. Because the Hamiltonian has one degree of freedom per carbon atom, and the response requires its spectrum, memory and run time grow with the size of the flake, which makes calculations for realistic structures increasingly demanding \cite{thongrattanasiri2012}.

An alternative is the continuum Dirac description, which is valid near the Dirac points of the band structure \cite{castro2009} and in which the edge termination enters through a boundary condition \cite{akhmerov2008}. Closed-form Dirac eigenstates are available for ribbons \cite{brey2006} and disks \cite{christensen2014}, but they rely on the separability of the problem and are therefore tied to specific geometries.

Here, we present a formulation for the electromagnetic scattering from graphene nanostructures of arbitrary shape, based on the coupled Dirac--Maxwell equations. The Dirac equation determines the current carried by the electrons of the sheet in response to the electromagnetic field, and Maxwell's equations determine the field radiated by that current. We demonstrate an end-to-end continuum solver, whose main features are as follows.
\begin{enumerate}
\item The Dirac eigenmodes of a sheet of arbitrary shape and prescribed edge termination are computed from a boundary integral equation discretized with the method of moments (MoM). The resulting nonlinear eigenvalue problem is solved by a contour-integral search, and spurious modes are identified and rejected.
\item The scattering problem is formulated as a second-kind Fredholm electromagnetic integral equation for the scattered vector potential, with a fully nonlocal current response built from the eigenmodes. It is solved by the MoM, with the singular kernels regularized.
\item Unlike TB methods, the discretization of the scattering problem is decoupled from the atomic structure of the lattice, so that the grid resolution is a numerical parameter chosen independently of the number of atoms.
\end{enumerate}

We present the formulation and implementation of the complete pipeline, from the edge-terminated Dirac eigenmodes to the scattered field, together with its validation on a nanodisk against an existing Dirac+RPA formulation and a demonstration on a bridged graphene dimer.

The remainder of this paper is organized as follows. Section~\ref{sec:formulation} states the problem and the resulting integral equation, with the nonlocal current response expressed in terms of the Dirac eigenmodes. Section~\ref{sec:eigenmodes} describes the computation of these eigenmodes, and Section~\ref{sec:solution} describes the MoM solution of the scattering problem. Section~\ref{sec:results} validates the solver against an existing Dirac+RPA formulation, presents convergence studies and computational cost, and shows an example of a bridged dimer. Section~\ref{sec:discussion} discusses the results, the relation of the method to local and atomistic models, and its limitations, and Section~\ref{sec:conclusion} concludes the paper. The physics underlying the nonlocal current response and the Green's tensor of the Dirac operator are derived in Appendices~\ref{app:current} and~\ref{app:green}, respectively.

\section{Problem Formulation}
\label{sec:formulation}
\begin{figure}[!t]
\centering
\includegraphics[width=\columnwidth]{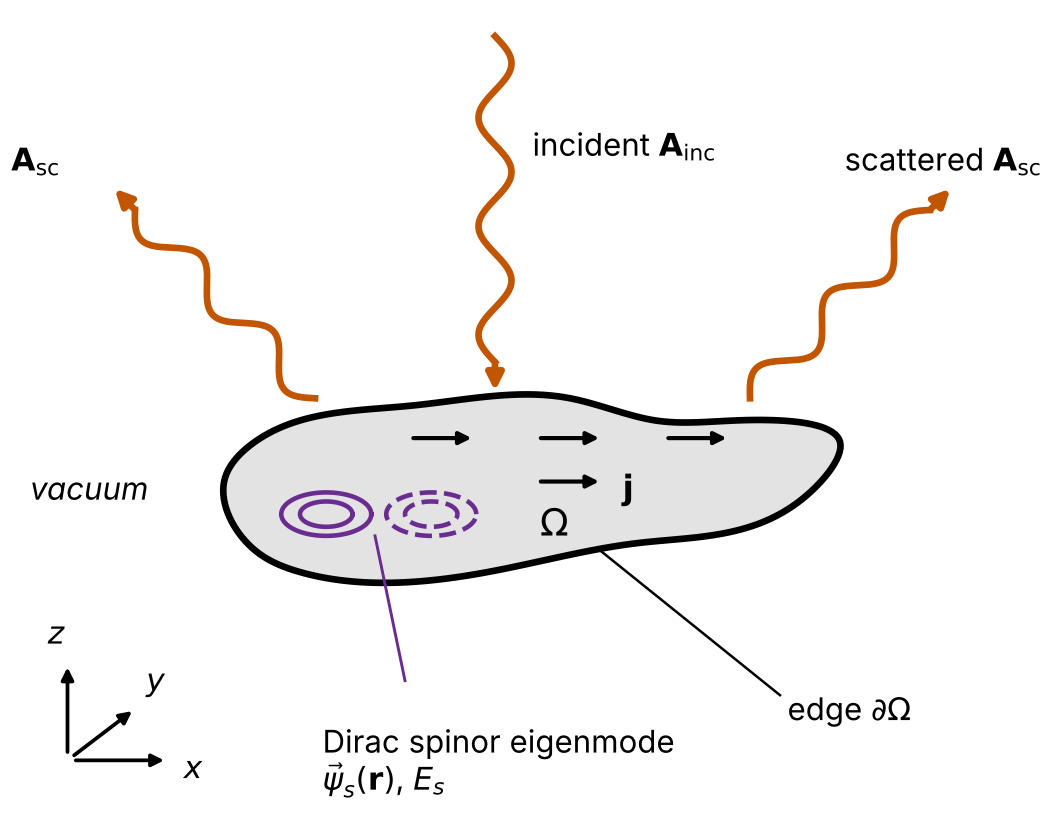}
\caption{Geometry of the problem. A graphene flake of arbitrary shape occupies a region $\Omega$ of the $xy$-plane with boundary $\partial \Omega$. An incident vector potential $\bm{A}_{\mathrm{inc}}$ induces the current $\bm{j}$, which radiates the scattered vector potential $\bm{A}_{\mathrm{sc}}$. The current response is built from the Dirac spinor eigenmodes $\vect{\psi_s}(\bm{r})$ with energies $E_s$ of the terminated sheet.}
\label{fig:geometry}
\end{figure}

Consider a graphene flake that occupies a bounded region $\Omega$ of the $xy$-plane with boundary $\partial \Omega$, surrounded by vacuum and illuminated by a monochromatic field with time dependence $\e^{- i \omega t}$. The fields are described in the Weyl gauge, in which the scalar potential is identically zero. Note that in this gauge the electric field is $\bm{E} = i \omega \bm{A}$. This gauge is adopted for its simplicity and is widely used in quantum-mechanical calculations. Our goal is to find the scattered vector potential $\bm{A}_{\mathrm{sc}}$ for a given incident vector potential $\bm{A}_{\mathrm{inc}}$. The geometry is shown in Fig.~\ref{fig:geometry}: the incident potential induces a surface current density $\bm{j}$ in the flake, which radiates the scattered potential, and the current response is determined by the Dirac eigenmodes of the flake. To this end, we need the relation between the current $\bm{j}[\bm{A}](\bm{r}, \omega)$ and the total vector potential $\bm{A}$ of angular frequency $\omega$.

\subsection{Nonlocal Current Response}
\label{sec:current_response}
Near the Dirac points, the electrons of graphene are described by the massless Dirac equation with Fermi velocity $v_f$, where $e$ is the elementary charge and $\tens{\bm{\sigma}} = \tens{\sigma_x} \bm{\hat{x}} + \tens{\sigma_y} \bm{\hat{y}}$ is the vector of the Pauli matrices $\tens{\sigma_x}$ and $\tens{\sigma_y}$ (Appendix~\ref{app:current}). The vector potential, rather than the electric field, is used because it is the natural variable of the Dirac equation, in which it enters directly through the coupling term $v_f e\,\tens{\bm{\sigma}} \cdot \bm{A}$ (Appendix~\ref{app:current}). Let $\vect{\psi_s}(\bm{r}) = [\psi_s^{A}(\bm{r}) \;\; \psi_s^{B}(\bm{r})]^T$, where $\psi_s^{A}(\bm{r})$ and $\psi_s^{B}(\bm{r})$ represent the wavefunctions on sublattices $A$ and $B$ respectively, and $E_s$ denote the eigenmodes and eigenenergies of the Dirac Hamiltonian $H = -i \hbar v_f \tens{\bm{\sigma}} \cdot \nabla$ on $\Omega$ with the edge boundary condition of Section~\ref{sec:eigenmodes}, and let $f(E)$ be the Fermi--Dirac distribution. For compactness, we define
\begin{align*}
\bm{\mathcal{J}}_{s s'}(\bm{r}) &= \vect{\psi^\dagger_s}(\bm{r}) \tens{\bm{\sigma}} \vect{\psi_{s'}}(\bm{r}), \\
V_{s s'}[\bm{A}] &= \int_\Omega \vect{\psi^\dagger_s}(\bm{r'}) \bigl( v_f e \tens{\bm{\sigma}} \cdot \bm{A}(\bm{r'}) \bigr) \vect{\psi_{s'}}(\bm{r'})\,d\bm{r'},
\end{align*}
the matrix elements of the current operator and of the perturbation $v_f e \tens{\bm{\sigma}} \cdot \bm{A}$ between the modes $s$ and $s'$, and $E_{s s'} = E_s - E_{s'}$ the difference of their energies. First-order time-dependent perturbation theory (Appendix~\ref{app:current}) then gives the current $\bm{j}[\bm{A}](\bm{r}, \omega)$ induced by a monochromatic vector potential $\bm{A}(\bm{r})$ of angular frequency $\omega$ as
\begin{flalign} \label{eq:current_final}
& \bm{j}[\bm{A}](\bm{r}, \omega) = e v_f \sum_{s} \sum_{s'} \bm{\mathcal{J}}_{s' s}(\bm{r})\, V_{s s'}[\bm{A}] & \nonumber \\
& \bigl[ f(E_{s'}) - f(E_s) \bigr] \left[ \frac{1}{E_{s s'} - \hbar \omega } - \frac{1}{E_{s s'}} \right] &
\end{flalign}
where $\hbar$ is the reduced Planck constant and the terms with $E_s = E_{s'}$ vanish, since $f(E_s) = f(E_{s'})$ there. Equation~\eqref{eq:current_final} is a nonlocal constitutive relation: the current at $\bm{r}$ depends on the potential at all points $\bm{r'}$ of the sheet through the overlap integrals of the eigenmodes. The mode sums run over a predetermined energy window.

The first term in the bracket is the response obtained from first-order perturbation theory. The second term removes the value of that response at $\omega = 0$. This is needed because a vector potential that does not vary in time cannot drive a current in the unperturbed system \cite{falkovsky2007}, whereas the first term alone gives a nonzero current in that limit (Appendix~\ref{app:current}). The subtraction does not depend on frequency and does not affect the $\omega$-dependent part of the response. The eigenmodes and eigenenergies depend only on the geometry and edge termination of the flake; the frequency, chemical potential, and temperature enter \eqref{eq:current_final} only through the energy denominators and the distribution $f(E)$.

\subsection{Integral Equation for the Scattered Potential}
\label{sec:integral_equation}
The scattered vector potential is radiated by the current that the total potential $\bm{A}_{\mathrm{inc}} + \bm{A}_{\mathrm{sc}}$ induces in the sheet, and it therefore satisfies
\begin{flalign} \label{eq:equation_final}
& \bm{A}_{\mathrm{sc}}(\bm{r}) - \mu_0 \int_\Omega \tens{G}(\bm{r}, \bm{r'}, \omega) \bm{j} [\bm{A}_{\mathrm{sc}}] (\bm{r'}, \omega)\,d\bm{r'} & \nonumber \\
& = \mu_0 \int_\Omega \tens{G}(\bm{r}, \bm{r'}, \omega) \bm{j}[\bm{A}_{\mathrm{inc}}](\bm{r'}, \omega)\,d\bm{r'} &
\end{flalign}
where $\mu_0$ is the vacuum permeability and $\tens{G}(\bm{r}, \bm{r'}, \omega) = (\tens{I} + \frac{1}{k^2} \nabla \nabla) \frac{\e^{i k |\bm{r} - \bm{r'}|}}{4 \pi  |\bm{r} - \bm{r'}|}$ is the three-dimensional free-space Green's dyadic for the Weyl gauge, with $k = \omega / c$ and $c$ the speed of light. Equation~\eqref{eq:equation_final} is a Fredholm integral equation of the second kind for $\bm{A}_{\mathrm{sc}}$. Once it is solved, the result is inserted into \eqref{eq:current_final} to obtain the induced current $\bm{j}[\bm{A}_{\mathrm{inc}} + \bm{A}_{\mathrm{sc}}](\bm{r}, \omega)$ on the lattice, from which near and far fields follow by standard radiation integrals. A phenomenological relaxation rate $\gamma$ is included by the substitution $\omega \to \omega + i \gamma$ in \eqref{eq:equation_final}.

The solution procedure therefore consists of two stages: the computation of the Dirac eigenmodes of the flake (Section~\ref{sec:eigenmodes}), followed by the MoM solution of \eqref{eq:equation_final} with \eqref{eq:current_final} (Section~\ref{sec:solution}).

\section{Computation of the Dirac Eigenmodes}
\label{sec:eigenmodes}
We obtain the eigenmodes of the terminated sheet with a boundary integral formulation.

\subsection{Dirac Eigenproblem With Edge Termination}
\label{sec:hardwall}
The termination of the lattice is described in the continuum model by a hard-wall boundary condition imposed on the Dirac equation \cite{mccann2004}, which can be written as
\begingroup\thickmuskip=3mu \medmuskip=2mu
\begin{equation} \label{eq:dirac_mass}
 E \vect{\psi_s}(\bm{r}) =
 \left\{ \begin{array}{@{}l@{\;\;}l@{}}
    -i \hbar v_f \tens{\bm{\sigma}} \cdot \nabla \vect{\psi_s}(\bm{r}), & \text{in } \Omega, \\
     (-i \hbar v_f \tens{\bm{\sigma}} \cdot \nabla + \hbar v_f \tens{M}(\bm{r})) \vect{\psi_s}(\bm{r}), & \text{on } \partial \Omega
\end{array} \right.
\end{equation}
\endgroup
where $\tens{M}(\bm{r})$ is a unitary Hermitian matrix that encodes the edge termination, corresponding to the matrix $\widetilde{M}$ in the Dirac equation of \cite{mccann2004}, and $\vect{\psi_s}$ and $E$ are an eigenmode and its energy. In what follows, $k = E / (\hbar v_f)$ denotes the wavenumber of an electron of energy $E$ in the sheet, not to be confused with the free-space wavenumber of Section~\ref{sec:integral_equation}. The domain $\Omega$ in \eqref{eq:dirac_mass} is the region occupied by the flake, and $\partial \Omega$ is its boundary.

\subsection{Green's Tensor and Boundary Integral Equation}
\label{sec:green_tensor}
Because the boundary acts as a source in \eqref{eq:dirac_mass}, the problem can be recast as a boundary integral equation using the Green's tensor $\tens{G}$ of the free Dirac operator. The tensor is defined by \eqref{eq:green_equations} and derived in Appendix~\ref{app:green}; its result is
\begingroup\setlength{\arraycolsep}{0pt}\medmuskip=1mu
\begin{align} \label{eq:green_tensor}
& \tens{G}(\bm{r}, \bm{r'}) = -i\frac{k}{4} \nonumber \\
& \cdot\,
\begin{bmatrix}
 H^{(1)}_0(kr) & i \frac{(x - x') - i(y - y')}{r} H^{(1)}_1(kr) \\
i \frac{(x - x') + i(y - y')}{r} H^{(1)}_1(kr) & H^{(1)}_0(kr)
\end{bmatrix}
\end{align}
\endgroup
where $H^{(1)}_0$ and $H^{(1)}_1$ are the Hankel functions of the first kind of orders zero and one, respectively, and $r = |\bm{r} - \bm{r'}| = \sqrt{(r_x - {r'}_x)^2 + (r_y - {r'}_y)^2}$. With this tensor, \eqref{eq:dirac_mass} becomes the boundary integral equation
\begin{equation} \label{eq:dirac_BIE}
\vect{\psi_s}(\bm{r}) = \oint_{\partial \Omega} \tens{G}(\bm{r}, \bm{r'}) \tens{M}(\bm{r'}) \vect{\psi_s}(\bm{r'})\,d\bm{r'}.
\end{equation}

\subsection{Method-of-Moments Discretization}
\label{sec:bie_mom}
We solve \eqref{eq:dirac_BIE} with the MoM \cite{spielman1972}. The contour is divided into small elements, and delta functions located at the center of each element serve as both basis and testing functions. Delta basis and testing functions are simple to implement and accurate, but they may require a fine boundary discretization; other choices of basis and testing functions may relax this requirement. For every pair of boundary points $i, j$, the discretization yields the matrix
\begin{equation} \label{eq:A}
\tens{A}_{i, j} (E) = \tens{G} (\bm{r_i}, \bm{r_j}) \tens{M}(\bm{r_j})\,d s_j
\end{equation}
where $d s_j$ is the length of the $j$th boundary element. The self-interaction term of the Green's tensor is approximated using the small-argument expansion of the Hankel functions:
\begingroup\setlength{\arraycolsep}{2pt}
\begin{align} \label{eq:green_self_term}
& \tens{G}(\bm{r}, \bm{r'}) = -\frac{ik}{4} \nonumber \\ & \cdot\, \begin{bmatrix} 
1 + \frac{2i}{\pi} \left[ \ln\left(\frac{k}{2}\right) + \mathcal{C} \right] & -\frac{i \kappa}{\pi k} \\ 
\frac{i \kappa}{\pi k} & 1 + \frac{2i}{\pi} \left[ \ln\left(\frac{k}{2}\right) + \mathcal{C} \right] 
\end{bmatrix}
\end{align}
\endgroup
where $\mathcal{C} = \ln\left( \frac{ds}{2} \right) - 1 + \gamma$ accounts for the length of the segment $ds$, $\gamma \approx 0.5772$ is the Euler--Mascheroni constant, and $\kappa = \frac{d\theta}{ds}$ accounts for the curvature of the segment. The values of $\vect{\psi_s}$ at all boundary points are then found from
\begin{equation} \label{eq:eigenvalue_modes}
 (0.5 \tens{I} - \tens{A}(E)) \vect{\psi_s} = 0
\end{equation}
where $\tens{I}$ is the identity matrix, and the factor $0.5$ accounts for the fact that the boundary values of $\vect{\psi_s}$ are taken as the average of the value inside the sheet and the value outside the sheet, where it is zero.

\subsection{Eigenenergy Search}
\label{sec:energy_search}
Equation~\eqref{eq:eigenvalue_modes} is a nonlinear eigenvalue problem, because the matrix $\tens{A}(E)$ depends on the energy. We find the eigenenergies in two steps. First, the desired energy range is scanned at constant intervals, and $\log |D(E)|$ is evaluated with $D(E) = \det (0.5 \tens{I} - \tens{A}(E))$; intervals in which this value dips are marked as candidates. Second, for each candidate interval we evaluate, on a contour that encloses the interval in the complex energy plane, the contour integrals
\begin{equation} \label{eq:contour_integrals}
\frac{1}{2 \pi i} \oint \frac{D'(E)}{D(E)}E^P\,dE, \qquad P = 1 \ldots N
\end{equation}
where $N$ is the number of eigenenergies in the interval and the integer $P$ is the power to which $E$ is raised in the integrand. The $P$th integral equals the sum $\sum_{n=1}^{N} E_n^P$ of the $P$th powers of the $N$ enclosed eigenenergies $E_n$. For $N = 1$, the single integral with $P = 1$ yields the eigenenergy directly; for $N > 1$, the $N$ integrals form a system of $N$ equations from which all $N$ eigenenergies are obtained. The zero-energy modes are found by evaluating the same integrals on a contour surrounding $E=0$ while omitting $E=0$ itself, and then solving \eqref{eq:eigenvalue_modes} specifically at $E=0$.

\subsection{Rejection of Spurious Modes}
\label{sec:spurious}
The modes found in this way include spurious ones, which belong to at least one of two categories and are handled differently.
\begin{enumerate}
\item \emph{Solutions of the complement problem.} The same boundary integral equation describes two problems: the terminated lattice, which is of interest here, and the complement problem of an infinite lattice with a hole. Modes of the complement problem are rejected by evaluating each mode at a group of points outside the boundary of the sheet and discarding those whose values there are not negligible compared to their values inside the boundary.
\item \emph{Under-resolved modes.} A mode that is a correct solution of the continuous equation but is under-resolved owing to the boundary discretization cannot be avoided. Such modes are identified by interpolating each mode and substituting it into the same boundary integral equation discretized at a finer resolution. A mode is discarded if this causes the residual to grow substantially or, for a mode at exactly $E=0$, if it does not cause the residual to shrink.
\end{enumerate}

\subsection{Evaluation of the Modes}
\label{sec:mode_evaluation}
Once the eigenenergies are found and the linear system resulting from substituting each energy into \eqref{eq:eigenvalue_modes} is solved, the eigenmodes in the interior of the sheet are obtained by evaluating the boundary integral equation at points inside the sheet:
\begin{equation} \label{eq:eigenmodes_cont}
\vect{\psi_s}(\bm{r}) = \oint_{\partial \Omega} \tens{G}(\bm{r}, \bm{r'}) \tens{M}(\bm{r'}) \vect{\psi_s}(\bm{r'})\,d\bm{r'}, \quad \bm{r} \in \Omega.
\end{equation}
Discretizing the contour with the elements of Section~\ref{sec:bie_mom} gives
\begin{equation} \label{eq:eigenmodes}
\vect{\psi_s}(\bm{r}) = \sum_b \tens{G} (\bm{r}, \bm{r_b}) \tens{M}(\bm{r_b}) \vect{\psi_s}(\bm{r_b})\,d s_b
\end{equation}
where $\bm{r_b}$ is the midpoint of the $b$th boundary element and $d s_b$ is its length. The modes evaluated in this way are represented using the pyramid functions of Section~\ref{sec:basis}.

\section{Method-of-Moments Solution of the Scattering Problem}
\label{sec:solution}
With the eigenmodes of Section~\ref{sec:eigenmodes} available, \eqref{eq:equation_final} is solved with the MoM \cite{harrington1968}.

\subsection{Basis and Testing Functions}
\label{sec:basis}
For both basis and testing functions, we use pyramid functions of width $2h$, such that each function covers a subgrid of $2 \times 2$ pixels:
\begingroup\thickmuskip=3mu \medmuskip=2mu
\begin{equation} \label{eq:pyramid}
 \mathrm{pyramid}(x, y) = \left\{ \begin{array}{@{}l@{\;\;}l@{}}
    \left(1 - \frac{|x|}{h}\right)\left(1 - \frac{|y|}{h}\right), & \text{if } |x|, |y| \le h \\
    0 & \text{otherwise.}
\end{array} \right.
\end{equation}
\endgroup
The pixels are square with side $h$. The pyramid functions are continuous and have a finite divergence, so no fictitious line charges arise at the pixel edges, and each function vanishes on the contour of the area it spans. The same function is used for the $x$ and $y$ components, so the representation is polarization agnostic and can represent the eigenmodes.
The basis and testing vectors are then
\begingroup\thickmuskip=3mu \medmuskip=2mu
\begin{align} \label{eq:basis_funcs}
 \bm{f}^x_{j, k} (x, y)  = \bm{w}^x_{j, k} (x, y)&= \mathrm{pyramid}(x-j \cdot h, y-k \cdot h) \hat{x}, \nonumber \\
 \bm{f}^y_{j, k} (x, y)  = \bm{w}^y_{j, k} (x, y) &= \mathrm{pyramid}(x-j \cdot h, y-k \cdot h) \hat{y}
\end{align}
\endgroup
so that $\bm{A}_{\mathrm{sc}}$ is approximated by
\begin{equation} \label{eq:A_sc_approx}
\bm{A}_{\mathrm{sc}}(x, y) = \sum_{j, k}  a_{j, k}^x \bm{f}^x_{j, k} (x, y) + a_{j, k}^y \bm{f}^y_{j, k} (x, y).
\end{equation}

\subsection{Linear Operator and Singularity Treatment}
\label{sec:operator}
The linear operator is chosen to be
\begin{equation} \label{eq:operator}
\begin{gathered}
L(\bm{R}, \omega, \bm{A}) = \bm{A} -  \mu_0 \int_\Omega \tens{G}(\bm{R},\omega) \bm{j}[\bm{A}](\bm{r'}, \omega)\,d \bm {r'}, \\ \bm{R}  = \bm{r} - \bm{r'}
\end{gathered}
\end{equation}
where
\begin{equation} \label{eq:green}
\tens{G}(\bm{R}, \omega) = (\tens{I} + \frac{1}{k^2} \nabla_r \nabla_r)g , \quad g=\frac{\e^{i k |\bm{R}|}}{4 \pi  | \bm{R}| }
\end{equation}
is the three-dimensional free-space Green's dyadic. We evaluate the inner product $\langle \bm{w}, L \bm{f} \rangle$, in which $\bm{j}[\bm{f}](\bm{r'}, \omega)$ denotes the current induced by the basis function $\bm{f}$ according to \eqref{eq:current_final}. The dyadic $\tens{G}$ contains a hypersingular term. We isolate it and apply integration by parts to the outer integral, using the fact that the pyramid testing function vanishes on the contour of the area it spans:
\begin{align} \label{eq:hypersingular}
 & \int_w \bm{w} \frac{1}{k^2} \nabla_{\bm{r}} \nabla_{\bm{r}}  \int_\Omega  g \bm{j}[\bm{f}](\bm{r'}, \omega)\,d\bm{r'}\,d\bm{r}  \nonumber \\
   = - &  \frac{1}{k^2} \int_w \nabla_{\bm{r}} \cdot \bm{w} \nabla_{\bm{r}} \int_\Omega g \bm{j}[\bm{f}](\bm{r'}, \omega) \,d \bm{r'}\,d \bm {r} \nonumber \\
   =  - & \frac{1}{k^2} \int_w \nabla_{\bm{r}} \cdot \bm{w} \int_\Omega (\nabla_{\bm{r}} g) \bm{j}[\bm{f}](\bm{r'}, \omega) \,d \bm{r'}\,d \bm {r}
\end{align}
where the subscript $w$ of the outer integrals denotes the area on which the testing function $\bm{w}$ is nonzero. Evaluating $\nabla g$ analytically turns the integral into
\begin{align} \label{eq:hypersingular_analytical}
& -\frac{1}{k^2} \int_{w}  \nabla_{\bm{r}} \cdot \bm{w} \nonumber \\ & \quad \int_\Omega \left( i k  - \frac{1}{|\bm{R}|} \right) \frac{\e^{i k |\bm{R}|}}{4 \pi  |\bm{R}|} \bm{\hat{R}} \cdot \bm{j}[\bm{f}](\bm{r'}, \omega)\,d\bm{r'}\,d\bm{r}
\end{align}
which has reduced the hypersingularity to a weak singularity. The expression can now be split into a singular and a regular part:
\begin{align} \label{eq:hypersingular_extracted}
& \frac{1}{4 \pi k^2} \int_{w}  \nabla_{\bm{r}} \cdot \bm{w}  \int_\Omega \frac{\hat{\bm{R}} \cdot \bm{j}[\bm{f}](\bm{r'}, \omega)}{| \bm{R}|^2}\,d\bm{r'}\,d\bm{r} \nonumber \\
  - &  \frac{1}{ k^2} \int_{w}  \nabla_{\bm{r}} \cdot \bm{w} \nonumber \\ & \quad \int_\Omega \frac{(i k |\bm{R}| - 1) \e^{i k | \bm{R} |} + 1}{4 \pi | \bm{R} |^2} \hat{\bm{R}} \cdot \bm{j}[\bm{f}](\bm{r'}, \omega)\,d\bm{r'}\,d\bm{r}.
\end{align}
Finally, because the eigenmodes are themselves represented using pyramid functions, the current is constructed as a superposition of products of pyramid functions. This permits one more integration by parts, which further reduces the singularity and makes this term numerically integrable:
\begin{equation} \label{hypersingular_IBP}
- \frac{1}{4 \pi k^2} \int_w \nabla_{\bm{r}} \cdot \bm{w} \int_\Omega \frac{1}{| \bm{R} |} \nabla_{\bm{r'}} \cdot \bm{j}[\bm{f}](\bm{r'}, \omega)\,d\bm{r'}\,d\bm{r}.
\end{equation}
After also isolating the $1/|\bm{R}|$ singularity in the remaining term of the Green's dyadic, the full inner product is
\begin{align} \label{eq:inner_product_final}
& \langle \bm{w}, L \bm{f} \rangle = \int_w \bm{w} \cdot \bm{f}\,d\bm{r} \nonumber \\
& - \mu_0 \int_w \bm{w} \cdot \int_\Omega  \tens{I}\frac{1}{4 \pi |\bm{R}|} \bm{j}[\bm{f}](\bm{r'}, \omega)\,d\bm{r'}\,d\bm{r} \nonumber \\
& + \mu_0 \int_w \bm{w} \cdot \int_\Omega  \tens{I}\ \frac{1 - \e^{i k |{\bm{R}|}}}{4 \pi |\bm{R}|} \bm{j}[\bm{f}](\bm{r'}, \omega)\,d\bm{r'}\,d\bm{r} \nonumber \\
 &+\frac{\mu_0}{4 \pi k^2} \int_w\nabla_{\bm{r}} \cdot \bm{w} \int_\Omega \frac{1}{| \bm{R} |} \nabla_{\bm{r'}} \cdot \bm{j}[\bm{f}](\bm{r'}, \omega)\,d\bm{r'}\,d\bm{r} \nonumber \\
 & +  \frac{\mu_0}{ k^2} \int_{w}  \nabla_{\bm{r}} \cdot \bm{w} \nonumber \\ & \int_\Omega \frac{(i k |\bm{R}| - 1) \e^{i k | \bm{R} |} + 1}{4 \pi | \bm{R} |^2} \hat{\bm{R}} \cdot \bm{j}[\bm{f}](\bm{r'}, \omega)\,d\bm{r'}\,d\bm{r}
\end{align}
where the outer integrals are over the area of the $2 \times 2$ subgrid spanned by $\bm{w}$, whereas the inner integrals are over the whole grid.

\subsection{Matrix Equation}
\label{sec:matrix}
The result is the matrix equation
\begin{align} 
    l_{mn} a &= b
    \nonumber \\
l_{mn}  &= 
 \begin{bmatrix} 
  \langle \bm{w}^x_m , L \bm{f}^x_n \rangle & \langle \bm{w}^x_m , L \bm{f}^y_n \rangle \\ 
   \langle \bm{w}^y_m , L \bm{f}^x_n \rangle & \langle \bm{w}^y_m , L \bm{f}^y_n \rangle \\ 
     \end{bmatrix} 
\nonumber \\
b &=  \begin{bmatrix} 
  \langle \bm{w}^x_m , s \rangle  \\ 
  ... \\
   \langle \bm{w}^y_m , s \rangle 
     \end{bmatrix}, \label{eq:matrix_eqs}
\end{align}
where $s(\bm{r}) = \mu_0 \int_\Omega \tens{G}(\bm{r}, \bm{r'}, \omega) \bm{j}[\bm{A}_{\mathrm{inc}}](\bm{r'}, \omega)\,d\bm{r'}$ is the source term, so that each entry of $b$ is the inner product of a testing function with $s$. These inner products are evaluated in the same way as $\langle \bm{w}, L \bm{f} \rangle$ in Section~\ref{sec:operator}, using the same integrations by parts and singularity extraction. The vector $a$ contains the coefficients of the basis functions that make up the solution. Here $L$ is the operator of \eqref{eq:operator} and the inner product is evaluated as in \eqref{eq:inner_product_final}. The matrix $l_{mn}$ is dense, and the system is solved directly by LU factorization.

\section{Numerical Results}
\label{sec:results}

\subsection{Reference Model and Simulation Parameters}
\label{sec:setup}
The solver is validated against the Dirac+RPA formulation of Christensen \emph{et al.} \cite{christensen2014}, whose details are given in the Supplemental Material of that paper. For disks, the separability of the geometry allows an angular-momentum decomposition of the RPA problem, which makes this formulation much simpler and faster to evaluate than the general problem. We evaluated it with our own implementation for disks. The validation is performed for a zigzag-terminated disk of radius $R = 40~\mathrm{nm}$, with a chemical potential $\mu_c = 0.4~\mathrm{eV}$, a temperature $T = 300~\mathrm{K}$, and a relaxation rate $\gamma = 0.02~\mathrm{fs^{-1}}$. The mode sums in \eqref{eq:current_final} are truncated to the energy window $-0.61~\mathrm{eV} \le E \le 0.61~\mathrm{eV}$. All scattering results for the disk are evaluated at $f = 41.36~\mathrm{THz}$. The sensitivity of the results to the energy window is examined in Section~\ref{sec:window}. All calculations use these parameters and an incident electric field that is $x$-polarized, propagates in the direction normal to the disk, and has a magnitude of $1~\mathrm{V/m}$.

\subsection{Convergence of the Mode Enumeration}
\label{sec:conv_modes}
\begin{figure}[!t]
\centering
\includegraphics[width=\columnwidth]{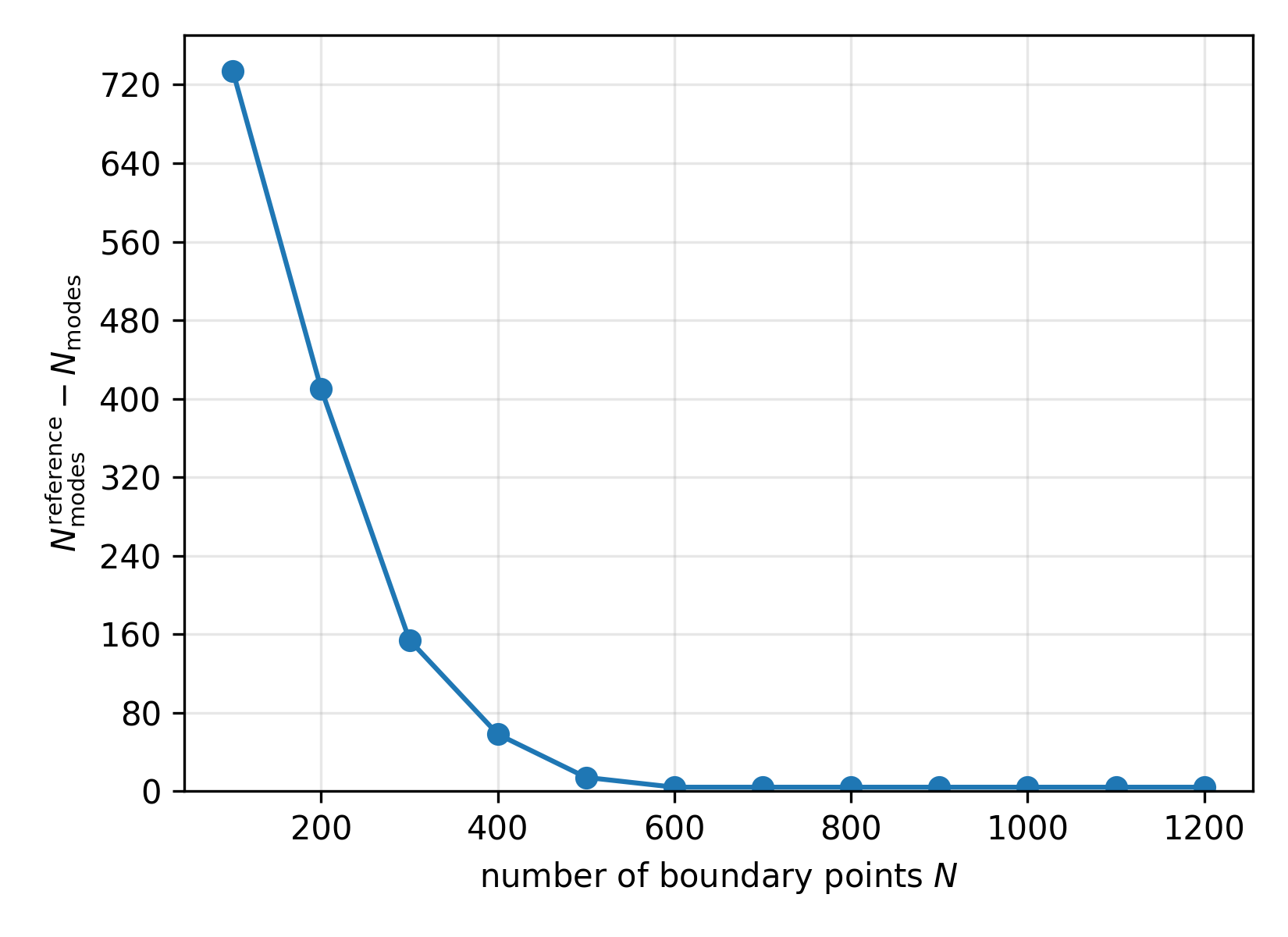}
\caption{Number of modes omitted by the solver, out of the $734$ modes that exist within the energy window according to the reference formulation, as a function of the number of boundary points.}
\label{fig:convergence_modes}
\end{figure}

We first test the convergence of the mode enumeration. Christensen \emph{et al.} impose a cutoff on the number of zero-energy modes based on the quantum number $\ell$. Because our solver does not obey this cutoff, all zero-energy modes outside it are ignored in this test. Fig.~\ref{fig:convergence_modes} shows the number of modes omitted by the solver, out of the $734$ modes that exist within the energy window according to the reference formulation, as a function of the number of boundary points. At $600$ boundary points the number of omitted modes reaches four and remains there, which indicates that the remaining missing modes are caused by the scanning interval used in the energy search and not by the boundary discretization.

\subsection{Convergence of the Scattering Solution}
\label{sec:conv_current}
\begin{figure}[!t]
\centering
\includegraphics[width=\columnwidth]{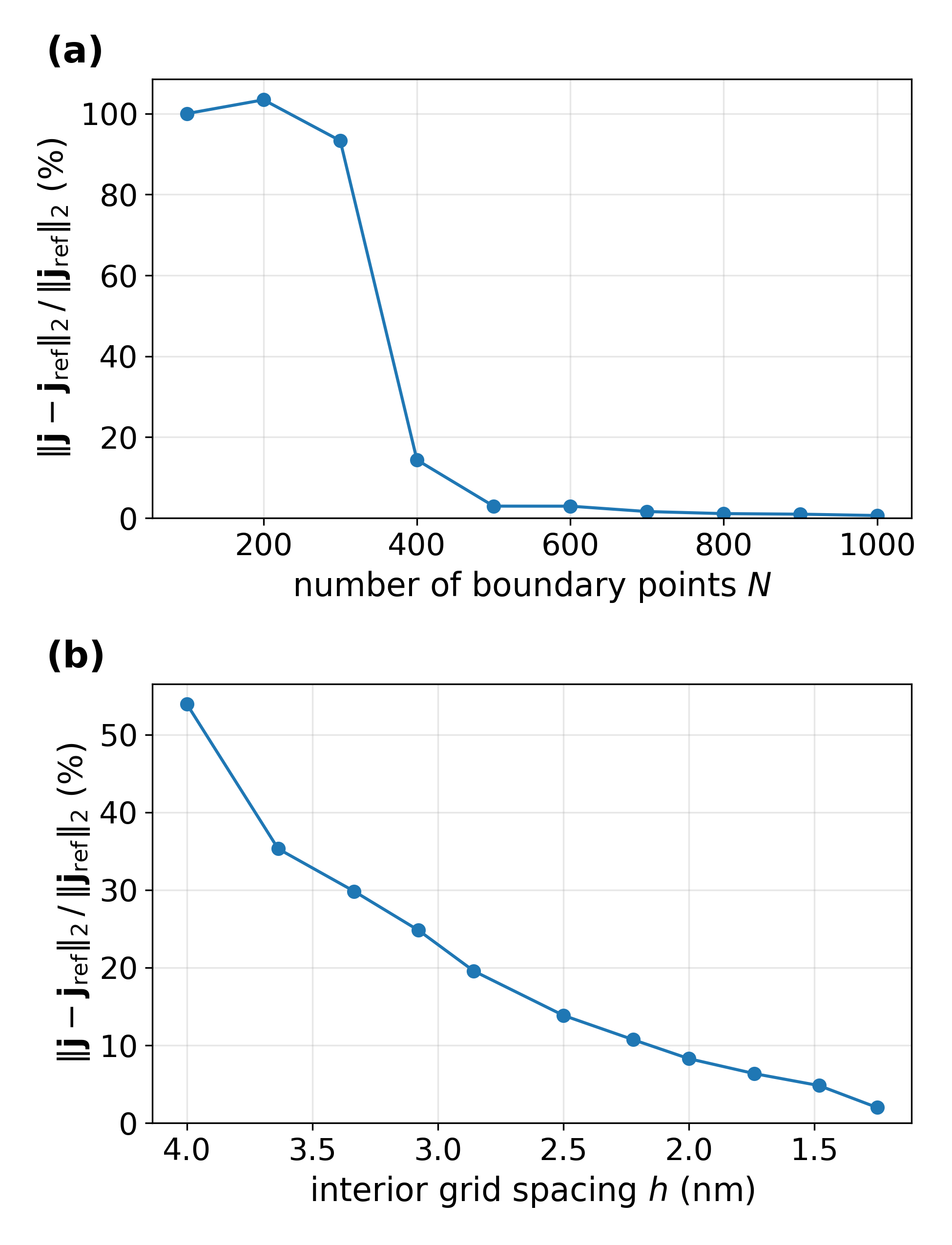}
\caption{Convergence of the induced current for different grid resolutions. (a) Number of boundary points ranging from $100$ to $1000$, with the reference solution computed with $1200$ boundary points and the interior grid spacing held constant at $1~\mathrm{nm}$. (b) Interior grid spacing ranging from 4 to 1.25~nm, with the reference solution computed with a spacing of $1~\mathrm{nm}$ and the number of boundary points held constant at $1200$.}
\label{fig:convergence_current_L2}
\end{figure}

Next, we test the convergence of the induced current for different resolutions of the boundary and interior grids. Convergence is measured by the relative $L_2$ error $\| \bm{j} - \bm{j}_{\mathrm{ref}} \|_2 / \| \bm{j}_{\mathrm{ref}} \|_2$, where $\bm{j} = \bm{j}[\bm{A}_{\mathrm{inc}} + \bm{A}_{\mathrm{sc}}](\bm{r}, \omega)$ is the induced current calculated for a given grid resolution and $\bm{j}_{\mathrm{ref}}$ is the same current calculated for the highest grid resolution. Fig.~\ref{fig:convergence_current_L2} shows a clear convergence trend as both grids are refined. In Fig.~\ref{fig:convergence_current_L2}(a), the result for $1100$ boundary points is omitted because its behavior was spurious compared to the overall trend.

\subsection{Validation Against the Dirac+RPA Formulation}
\label{sec:validation}
\begin{figure}[!p]
\centering
\includegraphics[width=\columnwidth]{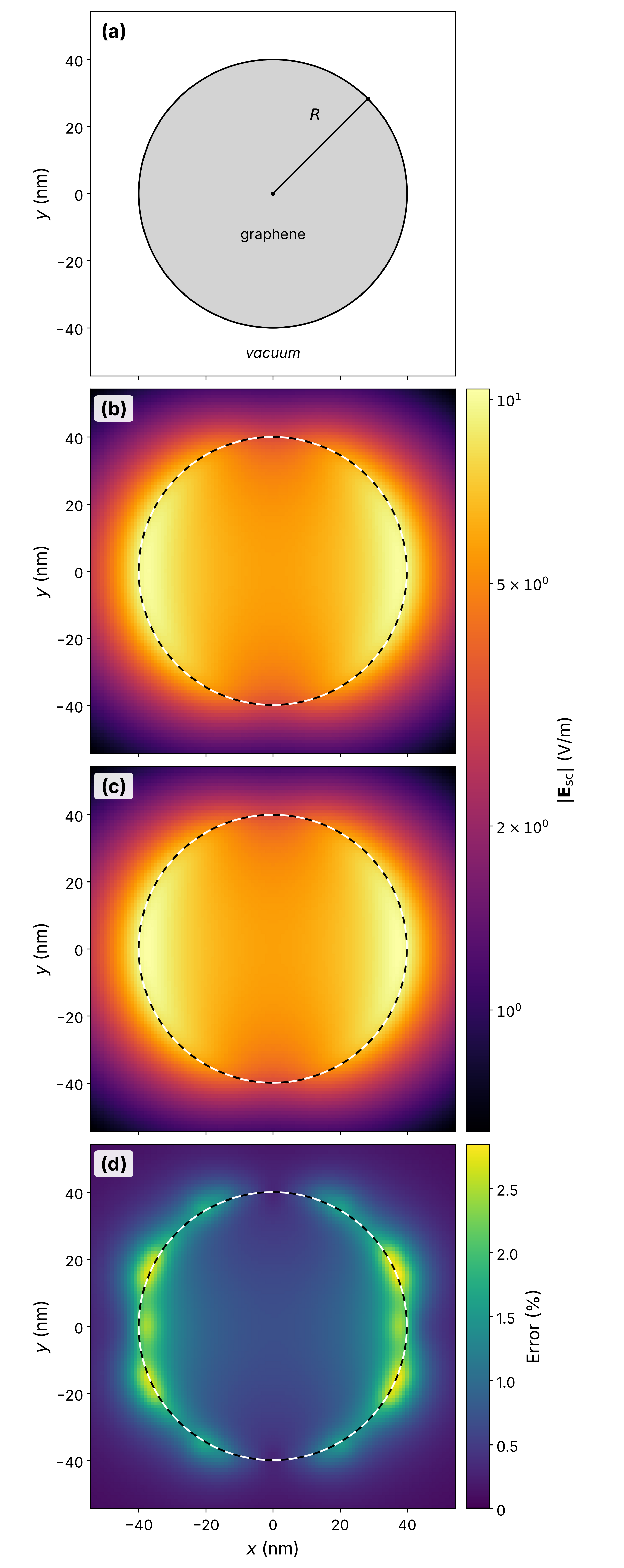}
\caption{Magnitude of the scattered near field $5~\mathrm{nm}$ above the disk. (a) Geometry of the disk, of radius $R = 40~\mathrm{nm}$. (b) Present solver. (c) The Dirac+RPA formulation of Christensen \emph{et al.} \cite{christensen2014}. (d) Normalized error between the two, which peaks at $2.847\%$.}
\label{fig:field_comparison}
\end{figure}

We then compare the solution at the highest resolution (interior grid spacing of $1~\mathrm{nm}$ and $1200$ boundary points) with the results of the Dirac+RPA formulation of Christensen \emph{et al.} \cite{christensen2014}. For this comparison, the cutoff on the edge modes of the reference formulation was matched to the edge modes found by our solver. Fig.~\ref{fig:field_comparison}(b)--(d) shows the magnitude of the scattered field $5~\mathrm{nm}$ above the disk of radius $R = 40~\mathrm{nm}$ (Fig.~\ref{fig:field_comparison}(a)) according to both calculations, together with the error. The error is defined as the magnitude of the difference between the fields of the two calculations, normalized by the maximum magnitude of the field of the reference calculation. The error peaks at the rim of the disk, where it is $2.847\%$, which shows good agreement between the two.

\subsection{Computational Cost}
\label{sec:cost}
For the $40~\mathrm{nm}$ disk, the mode enumeration took approximately 10 h on eight cores and required $10~\mathrm{GB}$ of memory, and the modes occupied about $400~\mathrm{MB}$ of storage. The solution of the current took a further 10 h on a single core. All computations were performed with Python scripts that rely heavily on vectorized NumPy operations.

\subsection{Energy Window and Grid Size}
\label{sec:window}
To estimate the error introduced by truncating the mode sums, we compared the results for several energy windows using the Dirac+RPA formulation, which agrees with the present solver (Section~\ref{sec:validation}), for disks of radius $20$ and $40~\mathrm{nm}$. The window of $\pm 3~\mathrm{eV}$ serves as the reference, since further increases change the result by less than $1\%$. Relative to this reference, the window of $\pm 0.61~\mathrm{eV}$ used above shifts the resonance by $3.5\%$ ($R = 20~\mathrm{nm}$) and $1.8\%$ ($R = 40~\mathrm{nm}$) and changes the near field on resonance, in the relative $L_2$ norm, by $6.7\%$ and $4.1\%$. For $\pm 1~\mathrm{eV}$ the near-field changes are $3.2\%$ and $2.0\%$, and for $\pm 2~\mathrm{eV}$ they are $0.75\%$ and $0.5\%$. The interior grid spacing follows from about seven points per Dirac wavelength at the edge of the window: $h = 1~\mathrm{nm}$ for $\pm 0.61~\mathrm{eV}$ ($\lambda \approx 6.8~\mathrm{nm}$) and $h \approx 0.6~\mathrm{nm}$ for $\pm 1~\mathrm{eV}$ ($\lambda \approx 4.1~\mathrm{nm}$). For the $40~\mathrm{nm}$ disk this corresponds to about $5000$ and $14\,000$ interior grid points, respectively, whereas a TB model of the same disk has about $190\,000$ atoms. For the $20~\mathrm{nm}$ disk, the figures are about $1300$ and $3600$ points against about $48\,000$ atoms. The grid of the scattering problem is thus roughly $13$ to $38$ times smaller than the TB lattice, at the cost of an energy-window error of a few percent.

\subsection{Bridged Dimer}
\label{sec:dimer}
As a final example, we consider a bridged dimer of zigzag-terminated graphene, whose boundary is terminated on the $A$ sublattice throughout. All parameters, including the energy window, the temperature, the relaxation rate, and the incident field, are those used so far, except for the chemical potential and the frequency, which are stated below, and the grid spacing, which is $h = 0.75~\mathrm{nm}$. Because no other nonlocal method is available for this geometry, the results cannot be validated independently and are presented as a demonstration of the capabilities of the solver.

\begin{figure}[!t]
\centering
\includegraphics[width=\columnwidth]{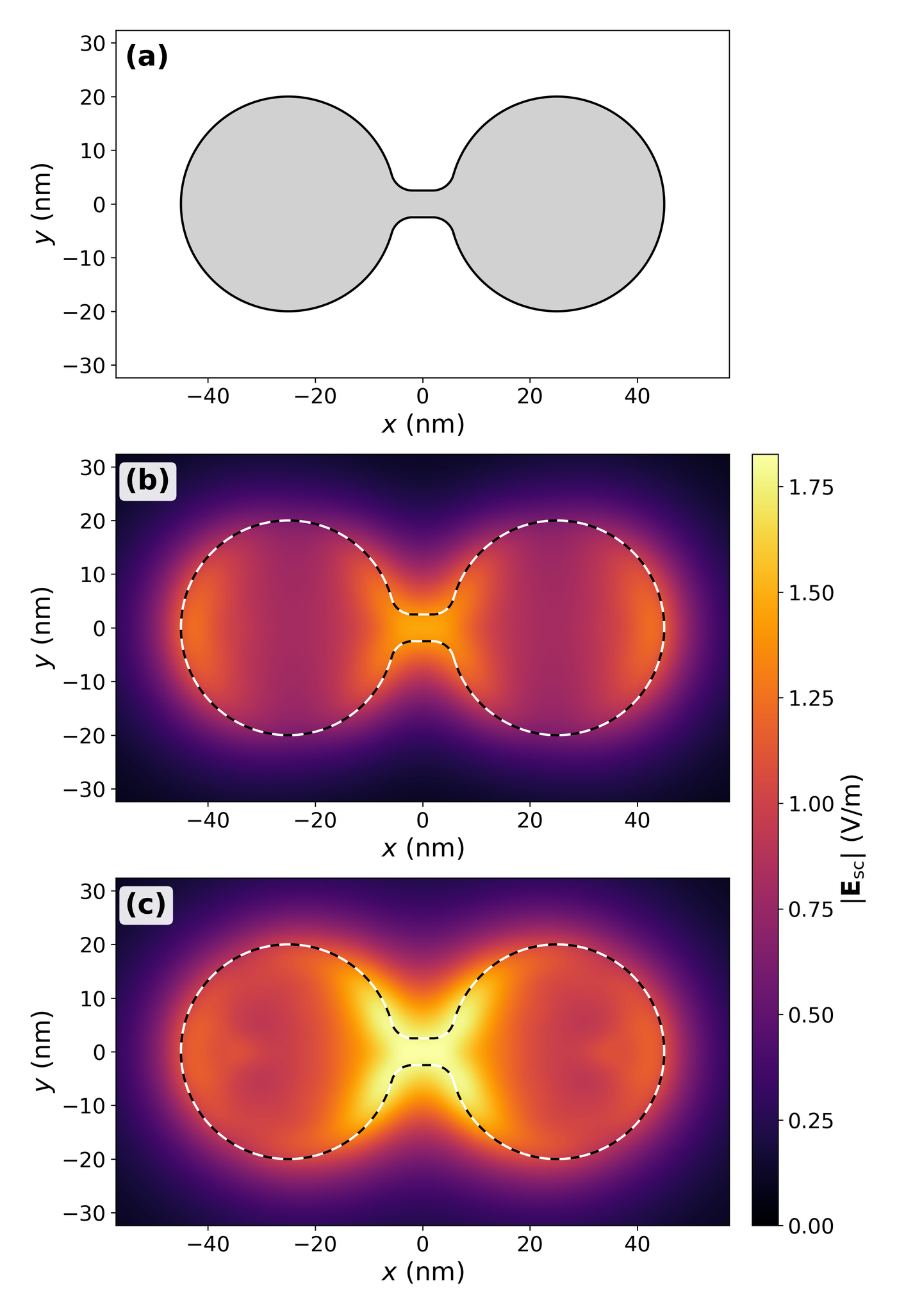}
\caption{Scattered field from a bridged graphene dimer, consisting of two disks of radius $20~\mathrm{nm}$ connected by a bridge of width $5~\mathrm{nm}$. (a) Geometry. (b) Magnitude of the scattered electric field for $\mu_c = 0.4~\mathrm{eV}$ at $\hbar\omega = 0.0756~\mathrm{eV}$ ($f = 18.3~\mathrm{THz}$). (c) The same for $\mu_c = 0.5~\mathrm{eV}$ at $\hbar\omega = 0.098~\mathrm{eV}$ ($f = 23.7~\mathrm{THz}$). The dashed line marks the boundary of the structure, and the color scale is shared by (b) and (c).}
\label{fig:dimer}
\end{figure}

Fig.~\ref{fig:dimer} shows the near field of two disks of radius $20~\mathrm{nm}$ connected by a bridge of width $5~\mathrm{nm}$ and length approximately $10~\mathrm{nm}$. The behavior of the bridge can be understood by analogy with a nanoribbon. The eigenmodes of a ribbon terminated on the same sublattice at both edges can be calculated analytically. Apart from non-propagating zero-energy edge states, a band gap opens at the Dirac point, and the ribbon behaves in a similar fashion to a semiconductor, with its conductivity controlled by the chemical potential. For $\mu_c = 0.4~\mathrm{eV}$ (Fig.~\ref{fig:dimer}(b), $\hbar\omega = 0.0756~\mathrm{eV}$, $f = 18.3~\mathrm{THz}$), no resonance is observed, and each disk exhibits the near field of a dipole, with maxima at its poles, so that the disks behave as weakly coupled dipoles. Raising the chemical potential to $\mu_c = 0.5~\mathrm{eV}$ (Fig.~\ref{fig:dimer}(c)), the bridge conducts, and a charge-transfer resonance appears at $\hbar\omega = 0.098~\mathrm{eV}$ ($f = 23.7~\mathrm{THz}$), where the disks no longer exhibit individual dipole fields, and the near field is concentrated at the bridge and along the inner rims of the disks, as is characteristic of a mode of the connected structure as a whole. This is of direct relevance to nanoantenna design: a pair of dipole-like elements joined by a bridge is a loaded antenna, and the chemical potential acts as a tunable load that switches the structure between two weakly coupled dipoles and a single mode of the connected structure, with a corresponding change in the near-field distribution and the resonant frequency. This kind of structure illustrates the strength of the present solver. A device about $90~\mathrm{nm}$ long contains approximately $10^{5}$ atoms, which makes a TB-RPA calculation demanding. A local conductivity model uses the conductivity of an infinite sheet and therefore does not capture the semiconductor-like behavior of the bridge.

\section{Discussion}
\label{sec:discussion}

\subsection{Summary of the Findings}
The results show that a continuum Dirac description, solved with boundary-integral and MoM techniques familiar from computational electromagnetics, reproduces the near field of the Dirac+RPA nanodisk formulation with a maximum error of $2.847\%$ (Fig.~\ref{fig:field_comparison}). Both the mode enumeration and the induced current converge as the boundary and interior grids are refined (Figs.~\ref{fig:convergence_modes} and~\ref{fig:convergence_current_L2}). The bridged dimer of Fig.~\ref{fig:dimer} demonstrates that the same approach applies to structures other than disks, and that the near field depends on the chemical potential through the conductivity of the bridge. The value of the present work lies in demonstrating this chain end to end.

\subsection{Relation to Local and Atomistic Models}
Local surface-conductivity models, which dominate antenna and scattering analysis, assign to each point of the sheet a response that depends only on the field at that point and carry no information on the edge. The present formulation retains both the spatial dispersion of the response and the dependence on edge termination, which are the effects identified in Section~\ref{sec:introduction} as relevant for structures approaching the nanometer scale. We did not compare the solver with a local-conductivity model in this paper, so the size of the differences for specific geometries is not quantified here.

The relation to TB methods is likewise conceptual. In a TB calculation, the number of degrees of freedom is set by the number of atoms and therefore grows with the area of the flake. In the present approach, the scattering problem is discretized on a grid whose spacing is chosen independently of the lattice constant, and the eigenmode problem is discretized only along the boundary contour, whose resolution is determined by the geometry and by the Dirac wavelengths within the retained energy window and not by the positions of individual atoms. The problem size, and hence the memory requirement, is therefore a numerical parameter that can be traded against accuracy, as illustrated by the convergence studies of Figs.~\ref{fig:convergence_modes} and~\ref{fig:convergence_current_L2}. In addition, because the eigenmodes depend only on geometry and termination, they can be computed once and reused for different frequencies, chemical potentials, and temperatures, which is convenient for parameter sweeps.

\subsection{Limitations}
Several limitations should be noted. First, the continuum Dirac model is valid at low energies, where the dispersion is linear, and for structures that are large compared with the lattice constant. For very small flakes, or for edge features that vary on the atomic scale, atomistic methods remain necessary and lie outside the scope of the present approach. Second, the computational cost is currently dominated by the mode enumeration and by the assembly of the dense system for the induced current, which required hours in the present implementation. The reported timings correspond to a prototype implementation in Python written as a demonstration, and no acceleration methods have been introduced. Third, the sheet is assumed to be suspended in vacuum, so substrates, gates, and neighboring structures are not yet included. Fourth, the mode sums are truncated to a finite energy window. The effect of this truncation was estimated for disks only (Section~\ref{sec:window}), and a systematic mode convergence study has not been performed. Finally, no direct benchmark against local-conductivity or TB calculations is presented. The results for the bridged dimer (Section~\ref{sec:dimer}) cannot be validated independently, and the bridge width of $5~\mathrm{nm}$ is close to the scale at which the continuum description is limited (first limitation). All of these points are the subject of subsequent work.

\subsection{Outlook}
Because the discretization is decoupled from the atomic lattice and the formulation is based on integral equations, the cost of the solver may be reduced by established numerical techniques. Directions beyond the scope of this paper include a full time-domain treatment, support for valley mixing, the inclusion of an externally applied voltage across the sheets, the inclusion of neighboring structures, and optimization of the implementation. Together, an externally applied voltage and neighboring structures would enable the simulation of graphene-based antennas, in addition to the nanoscatterers that can currently be simulated. The solver calculates the current on the sheet and, from it, the near and far fields, and hence it can provide quantities such as scattering and absorption cross sections. This is relevant to the analysis of graphene nanoscatterers and, more broadly, to graphene-based antenna design.

\section{Conclusion}
\label{sec:conclusion}
We have presented a continuum solver for the scattering from graphene nanostructures of arbitrary shape that is fully nonlocal and accounts for edge termination. The Dirac eigenmodes of the terminated sheet are obtained from a boundary integral equation, and the scattered potential follows from a second-kind integral equation solved with the MoM. The solver agrees with an existing Dirac+RPA nanodisk formulation and was demonstrated on a bridged dimer. To the best of our knowledge, this is the first solution of the coupled Dirac--Maxwell equations for graphene nanostructures of arbitrary shape. Its discretization is decoupled from the atomic lattice, and it opens the way to the simulation and design of graphene-based nanoscatterers beyond the geometries accessible to analytical models.

\appendices

\section{Derivation of the Nonlocal Current Response}
\label{app:current}
This appendix derives the current induced in graphene by a monochromatic vector potential, \eqref{eq:current_final}. The electrons near the Dirac points obey the Dirac equation
\begin{flalign} \label{eq:dirac}
& i \hbar \frac{\partial}{\partial t}\vect{\psi}(t, \bm{r}) = -i \hbar v_f \tens{\bm{\sigma}} \cdot \nabla \vect{\psi}(t, \bm{r}) & \nonumber \\
& {} + v_f e \tens{\bm{\sigma}} \cdot \bm{A}(t, \bm{r}) \vect{\psi}(t, \bm{r}) &
\end{flalign}
where
\begin{equation*} 
\tens{\bm{\sigma}} = \tens{\sigma_x} \bm{\hat{x}} + \tens{\sigma_y} \bm{\hat{y}}
\end{equation*}
and where the Pauli matrices are
\begin{equation*}
\tens{\sigma_x} =
 \begin{bmatrix}
 0 & 1\\
  1  & 0
\end{bmatrix}, \qquad
\tens{\sigma_y} =
 \begin{bmatrix}
 0 & -i \\
  i  & 0
 \end{bmatrix}.
\end{equation*}

We split the Dirac Hamiltonian into a time-independent part $H =  -i \hbar v_f \tens{\bm{\sigma}} \cdot \nabla$ and a time-dependent part $V(t, \bm{r}) =  v_f e \tens{\bm{\sigma}} \cdot \bm{A}(t, \bm{r})$, and we work in the interaction picture, in which a state $\vect{\psi}(t)$ is replaced by $\vect{\psi_I}(t) = \e^{i \frac{H}{\hbar} t} \vect{\psi}(t)$ and an operator $O$ by $O_I(t) = \e^{i \frac{H}{\hbar} t} O \, \e^{-i \frac{H}{\hbar} t}$. The evolution due to $H$ is thereby absorbed into the states and operators, and only the perturbation $V$ drives the evolution of $\vect{\psi_I}$. In particular, $H_I = H$, because $H$ commutes with $\e^{\pm i H t / \hbar}$, and $V_I(t, \bm{r}) = \e^{i \frac{H}{\hbar} t} V(t, \bm{r}) \e^{-i \frac{H}{\hbar} t}$. The Dirac equation in the interaction picture becomes
\begin{equation} \label{eq:dirac_interaction}
i \hbar \frac{\partial}{\partial t}\vect{\psi_I}(t, \bm{r}) = V_I(t, \bm{r}) \vect{\psi_I}(t, \bm{r}).
\end{equation}
Expressing $\vect{\psi}(t, \bm{r})$ as a superposition of eigenmodes of the time-independent part $H$,
\begin{equation} \label{eq:psi_eigenmodes}
\vect{\psi}(t, \bm{r}) = \sum_s c_s(t) \vect{\psi_s}(t, \bm{r}) = \sum_s c_s(t)  \e^{- i \frac{E_s}{\hbar} t}  \vect{\psi_s}(\bm{r})
\end{equation}
where $E_s$ is the energy of the eigenmode $\vect{\psi_s}(\bm{r})$, we find that $\vect{\psi_I}(t, \bm{r})$ becomes
\begin{equation} \label{eq:psi_I_eigenmodes}
\vect{\psi_I}(t, \bm{r}) = \sum_s c_s(t) \vect{\psi_s}(\bm{r})
\end{equation}
so that $\vect{\psi_I}(0, \bm{r}) = \vect{\psi}(0, \bm{r})$.

We now seek the coefficient $c_s(t)$. First-order time-dependent perturbation theory \cite{sakurai2011} yields
\begin{equation} \label{eq:c_s}
c_s(t) = -\frac{i}{\hbar}\int_0^t \int_\Omega \vect{\psi^\dagger_s}(\bm{r'}) V_I(t', \bm{r'}) \vect{\psi}(0, \bm{r'})\,d\bm{r'}\,dt'
\end{equation}
where we substitute $V_I(t, \bm{r}) = \e^{i \frac{H}{\hbar} t} ( v_f e \tens{\bm{\sigma}} \cdot \bm{A}(t, \bm{r}) ) \e^{-i \frac{H}{\hbar} t}$ and $\vect{\psi}(0, \bm{r}) = \sum_{s'} c_{s'}(0) \vect{\psi_{s'}}(\bm{r})$ to arrive at the following, where $V_{s s'}[\bm{A}(t')]$ is defined in Section~\ref{sec:current_response} for the potential $\bm{A}(t', \bm{r'})$ at time $t'$:
\begin{flalign} \label{eq:c_s_after_subs}
& c_s(t) = -\frac{i}{\hbar}\sum_{s'} c_{s'}(0) \int_0^t \e^{i \frac{E_{s s'}}{\hbar} t'}\, V_{s s'}[\bm{A}(t')]\,dt'. &
\end{flalign}
Because the vector potential $\bm{A}(t, \bm{r}) = \bm{A}(\bm{r}) \e^{-i \omega t} + \bm{A^*}(\bm{r}) \e^{i \omega t}$ is monochromatic (both the positive- and negative-frequency components are used to ensure that the Dirac operator remains Hermitian), we can apply the Fourier transform, and in the frequency domain
\begin{flalign} \label{eq:c_s_freq}
& c_s(\omega) = -\sum_{s'} c_{s'}(0) \biggl[ \frac{V_{s s'}[\bm{A}]}{E_{s s'} - \hbar \omega} + \frac{V_{s s'}[\bm{A^*}]}{E_{s s'} + \hbar \omega} \biggr]. &
\end{flalign}
At equilibrium, when $V(t, \bm{r}) = 0$, the coefficients $c_{s'}$ are constant, such that $c_{s', 0} = c_{s'}(0)$, and the equilibrium state can be defined as $\vect{\psi_0}(\omega, \bm{r})= \sum_{s'} c_{s', 0}  \vect{\psi_{s'}}(\bm{r})$.

We can now express the current using the linearized current operator:
\begin{flalign} \label{eq:current}
& \bm{j}[\bm{A}](\bm{r}, \omega) = -e v_f \bigl[ \vect{\psi_0^\dagger}(\omega, \bm{r}) \tens{\bm{\sigma}} \vect{\psi}(\omega, \bm{r}) & \nonumber \\
& {} + \vect{\psi^\dagger}(\omega, \bm{r}) \tens{\bm{\sigma}} \vect{\psi_0}(\omega, \bm{r}) \bigr] & \nonumber \\
& = e v_f \sum_{s} \sum_{s'} \sum_{s''} & \nonumber \\
& \biggl\{ \bm{\mathcal{J}}_{s'' s}(\bm{r})\, c_{s'', 0}^* c_{s', 0} \bigl[ \frac{V_{s s'}[\bm{A}]}{E_{s s'} - \hbar \omega} + \frac{V_{s s'}[\bm{A^*}]}{E_{s s'} + \hbar \omega} \bigr] & \nonumber \\
& {} + \bm{\mathcal{J}}_{s s''}(\bm{r})\, c_{s'', 0} c_{s', 0}^* \bigl[ \frac{V_{s' s}[\bm{A^*}]}{E_{s s'} - \hbar \omega} + \frac{V_{s' s}[\bm{A}]}{E_{s s'} + \hbar \omega} \bigr] \biggr\}. &
\end{flalign}
The coefficients $c_{s, 0}$ describe the probability of finding the eigenmode $\vect{\psi_s}$. In the thermodynamic average, $\langle c_{s'', 0}^* c_{s',0} \rangle = \langle c_{s'', 0} c_{s',0}^* \rangle = f(E_{s'}) \delta_{s' s''}$, where $f(E)$ is the Fermi--Dirac distribution, the equilibrium average occupation of a single-particle state of energy $E$ \cite{ashcroft1976}. This leads to the complete expression for the current:
\begin{flalign} \label{eq:current_fermi_dirac}
& \bm{j}[\bm{A}](\bm{r}, \omega) = e v_f \sum_{s} \sum_{s'} f(E_{s'}) & \nonumber \\
& \biggl\{ \bm{\mathcal{J}}_{s' s}(\bm{r}) \biggl[ \frac{V_{s s'}[\bm{A}]}{E_{s s'} - \hbar \omega} + \frac{V_{s s'}[\bm{A^*}]}{E_{s s'} + \hbar \omega} \biggr] & \nonumber \\
& {} + \bm{\mathcal{J}}_{s s'}(\bm{r}) \biggl[ \frac{V_{s' s}[\bm{A^*}]}{E_{s s'} - \hbar \omega} + \frac{V_{s' s}[\bm{A}]}{E_{s s'} + \hbar \omega} \biggr] \biggr\}. &
\end{flalign}
Switching the indices $s$ and $s'$ in the third and fourth terms allows the first term to be summed with the fourth and the second term with the third:
\begin{flalign} \label{eq:current_index}
& \bm{j}[\bm{A}](\bm{r}, \omega) = e v_f \sum_{s} \sum_{s'} \bm{\mathcal{J}}_{s' s}(\bm{r}) \bigl[ f(E_{s'}) - f(E_s) \bigr] & \nonumber \\
& \biggl[ \frac{V_{s s'}[\bm{A}]}{E_{s s'} - \hbar \omega} + \frac{V_{s s'}[\bm{A^*}]}{E_{s s'} + \hbar \omega} \biggr]. &
\end{flalign}
Finally, to match our time-evolution convention, we keep only the $\e^{- i \omega t}$ component, which is the first term of \eqref{eq:current_index}. This term is the response of the current at frequency $\omega$. Physically, the current has to vanish when the vector potential does not vary in time \cite{falkovsky2007}. Evaluated at $\omega = 0$, however, this expression is generally nonzero. Following \cite{falkovsky2007}, we therefore subtract its $\omega = 0$ value. Since $\omega$ enters only through the energy denominator, this replaces $1 / (E_{s s'} - \hbar \omega)$ by $1 / (E_{s s'} - \hbar \omega) - 1 / E_{s s'}$, and gives
\begin{flalign*}
& \bm{j}[\bm{A}](\bm{r}, \omega) = e v_f \sum_{s} \sum_{s'} \bm{\mathcal{J}}_{s' s}(\bm{r})\, V_{s s'}[\bm{A}] & \nonumber \\
& \bigl[ f(E_{s'}) - f(E_s) \bigr] \left[ \frac{1}{E_{s s'} - \hbar \omega } - \frac{1}{E_{s s'}} \right] &
\end{flalign*}
which is \eqref{eq:current_final} of Section~\ref{sec:current_response}.

\section{Derivation of the Green's Tensor of the Dirac Operator}
\label{app:green}
This appendix derives the Green's tensor used in Section~\ref{sec:green_tensor}, which is the Green's tensor for the Dirac equation \eqref{eq:dirac_mass}, in which the boundary term acts as a source. We first split the tensor into two vectors, which satisfy
\begin{subequations}\label{eq:green_equations}
\begin{align}
\label{eq:ga_vector_equation}
 \begin{bmatrix}
 k & i(\frac{\partial}{\partial x} - i\frac{\partial}{\partial y}) \\
  i(\frac{\partial}{\partial x}  + i\frac{\partial}{\partial y})  & k
 \end{bmatrix}  
 \vect{G_a} (\bm{r}, \bm{r'}) = 
 \begin{bmatrix}
 \delta (\bm{r} - \bm{r'}) \\
0
 \end{bmatrix} \\
 \label{eq:gb_vector_equation}
  \begin{bmatrix}
 k & i(\frac{\partial}{\partial x} - i\frac{\partial}{\partial y}) \\
  i(\frac{\partial}{\partial x}  + i\frac{\partial}{\partial y})  & k
 \end{bmatrix}  
 \vect{G_b} (\bm{r}, \bm{r'}) = 
 \begin{bmatrix}
 0\\
\delta (\bm{r} - \bm{r'})
 \end{bmatrix} 
\end{align}
\end{subequations}
where $k=\frac{E}{\hbar v_f}$. Considering the first of these equations, \eqref{eq:ga_vector_equation}, we split it into two scalar equations:
\begin{subequations}\label{eq:ga_equations}
\begin{align}
\label{eq:ga_equation_1}
k G_{a1} (\bm{r}, \bm{r'}) +  i(\frac{\partial}{\partial x} - i\frac{\partial}{\partial y}) G_{a2} (\bm{r}, \bm{r'}) = \delta (\bm{r} - \bm{r'})\\
\label{eq:ga_equation_2}
 i(\frac{\partial}{\partial x}  + i\frac{\partial}{\partial y}) G_{a1} (\bm{r}, \bm{r'}) + k G_{a2} (\bm{r}, \bm{r'}) = 0.
\end{align}
\end{subequations}
Multiplying \eqref{eq:ga_equation_2} by the operator $(\frac{\partial}{\partial x}  - i\frac{\partial}{\partial y})$ yields
\begin{equation} \label{eq:ga1_equation_1}
i \nabla_{2D}^2 G_{a1} (\bm{r}, \bm{r'}) + (\frac{\partial}{\partial x}  - i\frac{\partial}{\partial y})k G_{a2} (\bm{r}, \bm{r'}) = 0
\end{equation}
and substituting \eqref{eq:ga_equation_1} into \eqref{eq:ga1_equation_1} leads to
\begin{equation} \label{eq:ga1_equation_2}
(\nabla_{2D}^2 + k^2) G_{a1} (\bm{r}, \bm{r'}) = k \delta (\bm{r} - \bm{r'}).
\end{equation}
Equation~\eqref{eq:ga1_equation_2} is a standard two-dimensional Helmholtz equation, whose solution is
\begin{equation} \label{eq:ga1}
G_{a1} (\bm{r}, \bm{r'}) = -i\frac{k}{4} H^{(1)}_0 (k r)
\end{equation}
where $H^{(1)}_0$ is the Hankel function of the first kind and order zero, and $r = |\bm{r} - \bm{r'}| = \sqrt{(r_x - {r'}_x)^2 + (r_y - {r'}_y)^2}$. Substituting \eqref{eq:ga1} back into \eqref{eq:ga_equation_2} gives
\begin{equation} \label{eq:ga2}
G_{a2} (\bm{r}, \bm{r'}) = k \frac{( x - x' ) + i ( y - y' )}{4r } H^{(1)}_1 (k r)
\end{equation}
where $H^{(1)}_1$ is the Hankel function of the first kind and order one. Solving similarly for $\vect{G_b} (\bm{r}, \bm{r'})$ yields the Green's tensor \eqref{eq:green_tensor}.

\section*{Acknowledgment}
The authors acknowledge the use of Claude Opus 5 (Anthropic) \cite{anthropic2026} for code optimization and debugging assistance. The authors retain full responsibility for the validation of the code and the final results.

\bibliographystyle{IEEEtran}
\bibliography{refs}

\end{document}